\documentclass[aps,prb,twocolumn,superscriptaddress,longbibliography,floatfix]{revtex4-2}
\usepackage{placeins}
\usepackage{amsmath,amssymb,amsfonts,bm,graphicx,booktabs,xcolor,hyperref}
\hypersetup{colorlinks=true,citecolor=blue,linkcolor=blue,urlcolor=blue}
\newcommand{\BZ}{\mathrm{BZ}}
\newcommand{\kb}{k_{\mathrm B}}

\newcommand{\br}[1]{\boldsymbol{#1}}
\begin{document}
\title{Spin-Selective Floquet Topology and Anomalous Transverse Transport in Bicircularly Driven Honeycomb Antiferromagnets}
\author{Mudasir Shah}
\affiliation{Department of Physics, Texas Tech University Lubbock, Texas, United States}
\author{Laiba Saifullah}
\affiliation{Department of Physics, Quaid-i-Azam University, Islamabad, Pakistan}
\author{Muzamil Shah}
\email{muzamil@qau.edu.pk}
\affiliation{Department of Physics, Quaid-i-Azam University, Islamabad, Pakistan}
\begin{abstract}
We investigate the control of spin-selective Floquet topology and anomalous transverse responses in a compensated honeycomb antiferromagnet illuminated by counter-rotating bichromatic circularly polarized light. The relative phase and amplitude of the second harmonic reshape the Floquet mass, causing the two staggered-exchange spin sectors to undergo distinct band inversions. Exact one-period evolution yields $C=0,1,2$ Chern phases, including two $C=1$ states in which opposite conserved spin sectors carry the chiral boundary channel. Valley-gap transitions, full-zone ribbon spectra, and quasienergy-gap winding calculations consistently characterize these topological sectors. We further study the anomalous Hall, Nernst, and thermal Hall response kernels of the light-dressed effective bands. Their spin- and valley-dependent profiles reveal how optical control redistributes Berry curvature, producing different finite-doping responses even for configurations with identical total Chern numbers. The low-temperature limits recover the Chern-band Hall and Wiedemann--Franz relations within the equilibrium-occupation approximation. These results link phase-controlled spin-selective topology to the geometric structure of transverse thermoelectric and thermal responses.
\end{abstract}
\maketitle

\section{Introduction}
Selecting an electronic topological phase without changing the underlying material is a central goal of coherent light--matter control. In two-dimensional systems, a periodic field can reshape hopping amplitudes, generate time-reversal-breaking masses, and reorganize Berry curvature in momentum space. The static Haldane model supplied the lattice prototype for a zero-field Chern insulator~\cite{Haldane1988}. Circular irradiation of honeycomb Dirac bands provided its dynamical counterpart: virtual interband processes produce a Chern-insulating effective Hamiltonian without any static magnetic field~\cite{OkaAoki2009,Kitagawa2011}, and quantum-well Floquet topological insulators gave a complementary setting~\cite{Lindner2011}. Periodically driven topology is characterized not only by Chern indices of Floquet bands but also by gap-dependent winding invariants and chiral spectral flow across the full quasienergy zone~\cite{Rudner2013,RudnerLindner2020}. This matters whenever a transition is inferred from a truncated high-frequency Hamiltonian rather than from the one-period evolution operator. The Floquet--Sambe construction defines the quasienergy problem~\cite{Shirley1965,Sambe1973}, and controlled high-frequency expansions provide its static approximations~\cite{Bukov2015,Eckardt2015,Mikami2016,OkaKitamura2019}.

Compensated antiferromagnets provide another setting for manipulating spin-dependent electronic states without a net equilibrium magnetization. Conventional bipartite antiferromagnets can retain spin-degenerate bands through combined $\mathcal{PT}$ symmetry, whereas altermagnets exhibit momentum-dependent spin splitting associated with their distinct crystal and magnetic symmetries~\cite{Smejkal2022PRX,Smejkal2022Landscape,Hayami2019,Yuan2020}. Optical manipulation of magnetic symmetry and spin-dependent band structures has consequently attracted considerable interest, including Floquet engineering of unconventional collinear magnets. These developments motivate examining the topological consequences of periodic light in compensated magnetic lattices.

Periodic illumination has already been used to modify topological gaps and Hall responses in honeycomb Dirac systems~\cite{OkaAoki2009,Kitagawa2011,YangTong2022}. Bichromatic and bicircular fields extend this control through the interference of the fundamental and second-harmonic components: earlier studies have demonstrated optical manipulation of magnetic symmetries and photocurrents~\cite{Trevisan2022,Ikeda2023}, topological transitions and Hall responses in altermagnets~\cite{Ganguli2026}, and nonlinear Hall effects and Chern phases in odd-parity magnetic systems~\cite{RejaNarayan2026,Tian2026}. Related studies address light-induced unconventional magnetic order and spin splitting~\cite{Zhu2026,Huang2026,Liu2026,Li2026}, while recent work on honeycomb antiferromagnets reports control of spin--valley band splittings using bicircular light~\cite{ZhuSmall2026}. Together, these results establish coherent optical control of magnetic bands and their Berry curvature and provide the context for examining spin-resolved Chern topology and its transverse response in a compensated honeycomb lattice.

In this work, we investigate the spin-resolved band topology of a honeycomb antiferromagnet under counter-rotating $\omega$--$2\omega$ illumination. We demonstrate that the relative optical phase and harmonic amplitude ratio select the topologically active conserved spin channel, producing $C=0,1,2$ phases and two distinct $C=1$ configurations. The transitions are characterized by the exact Floquet phase diagram, spin-resolved band structure and Berry curvature, and by the correspondence between quasienergy-gap winding and chiral ribbon modes. We further calculate anomalous Hall, Nernst, and thermal Hall response kernels and resolve their spin and valley contributions, showing that light-controlled Berry-curvature redistribution changes the energy dependence of transverse response both across and within a given Chern phase.

The topological and thermal analyses are complementary. The Chern number fixes the Hall response of a fully occupied isolated band, whereas the Nernst response emphasizes curvature near thermally active band edges and the thermal Hall kernel weights the occupied spectrum differently~\cite{Xiao2010,XiaoYao2006,Qin2011,Luttinger1964,JonsonMahan1980}. Consequently, optical protocols with equal Chern numbers need not produce identical finite-doping curves. This distinguishes the present mechanism and its response signatures from our earlier linearly driven $d$-wave altermagnet study~\cite{Maryam2026}, where the magnetic symmetry and polarization dependence were different.

The intrinsic transport coefficients are evaluated using equilibrium occupations of the effective Floquet bands; a driven steady state additionally depends on relaxation and micromotion~\cite{Seetharam2015,Dehghani2015,Matsyshyn2023}.

\section{Model and Floquet Hamiltonian}
\subsection{Honeycomb antiferromagnet}
We use a nearest-neighbor honeycomb lattice with hopping $t$ and opposite on-site exchange on sublattices $A$ and $B$. For conserved spin $s=\pm1$, the instantaneous Bloch Hamiltonian in the sublattice basis is
\begin{align}
H_s(\br k,t)&=\begin{pmatrix}s h_z&f(\br k,t)\\ f^*(\br k,t)&-s h_z\end{pmatrix},\notag\\
f(\br k,t)&=t\sum_{j=1}^{3}e^{i[\br k+\br A(t)]\cdot\br\delta_j}.
\label{eq:ham}
\end{align}
The nearest-neighbor bond length is $a$; the momentum-space vector potential includes $e/\hbar$ and the dimensionless Peierls amplitudes are $A_1a$ and $A_2a$. In units $a=1$, the three bonds are $\br\delta_1=(0,1)$ and $\br\delta_{2,3}=(\pm\sqrt3/2,-1/2)$. The optical field is parametrized by
\begin{align}
A_x(t)&=A_1\cos\omega t+A_2\cos(2\omega t+\phi),\\
A_y(t)&=\eta_1A_1\sin\omega t+\eta_2A_2\sin(2\omega t+\phi),
\label{eq:field}
\end{align}
with $\eta_{1,2}=\pm1$ the helicities. Unless otherwise specified, $\eta_1=+1$, $\eta_2=-1$, $h_z/t=0.2$, $A_1a=1.35$, and $\hbar\omega/t=6$. The primary $C=1$ and $C=2$ operating points both have $r=A_2/A_1=0.5$, at $\phi=0$ and $\phi=\pi/2$, respectively. We use reciprocal primitive coordinates $(u,v)$ defined by $\br a_1=\br\delta_1-\br\delta_3$ and $\br a_2=\br\delta_1-\br\delta_2$, with inequivalent valleys at $(1/3,2/3)$ and $(2/3,1/3)$.

\subsection{Exact Floquet evolution and topological invariants}
The electronic topology under bichromatic illumination is determined from the one-period evolution operator,
\begin{equation}
U_s(\br k,T)={\cal T}\exp\left[-\frac{i}{\hbar}\int_0^T H_s(\br k,t)\,dt\right],\qquad T=\frac{2\pi}{\omega}.
\label{eq:ut}
\end{equation}
Its eigenvalues define the Floquet quasienergies, and the Berry curvature of the corresponding eigenstates yields the spin-resolved Chern numbers $C_s$~\cite{Fukui2005}. For the lower Floquet band of each spin sector,
\begin{equation}
C_s=\frac{1}{2\pi}\int_{\BZ}d^2k\,\Omega^{F}_{s,-}(\br k),\qquad C=C_-+C_+.
\end{equation}
Here $\Omega^{F}_{s,-}$ is the Berry curvature of the stroboscopic Floquet eigenstate.

We also characterize the zero- and zone-edge quasienergy gaps through the Floquet winding invariants $W_{0,s}$ and $W_{\pi,s}$~\cite{Rudner2013}. In our sign and band-order conventions they satisfy
\begin{equation}
 C_s=W_{0,s}-W_{\pi,s}.
 \label{eq:bulkedge}
\end{equation}
The combination of spin-resolved Chern indices, gap winding numbers, and ribbon quasienergy spectra connects the bulk topology to the chiral edge modes. For a gap at $\epsilon$, we use the periodized evolution $V_{\epsilon,s}=U_s(t)e^{iH_{\mathrm{eff},\epsilon,s}t/\hbar}$, where the logarithm of $U_s(T)$ has its branch cut in that gap. In reciprocal primitive coordinates $(u,v)$ and $q=t/T$, the invariant is
\begin{align}
W_{\epsilon,s}&=\frac{1}{8\pi^2}\int_0^1dq\,du\,dv\,\notag\\
&\quad\times\mathrm{Tr}\bigl[(V^{-1}\partial_qV)[V^{-1}\partial_uV,V^{-1}\partial_vV]\bigr].
\end{align}

\subsection{High-frequency effective Hamiltonian}
Writing $H_s(t)=\sum_m H_{s,m}e^{-im\omega t}$ (so that $f(\br k,t)=\sum_m f_m(\br k)e^{-im\omega t}$), the leading van Vleck Hamiltonian is
\begin{equation}
H^{(1)}_{\mathrm{vV},s}=H_{s,0}+\sum_{m\ne0}\frac{[H_{s,-m},H_{s,m}]}{2m\hbar\omega}.
\label{eq:vv1}
\end{equation}
Its sublattice mass in our Fourier convention is
\begin{align}
M(\br k)&=\sum_{m\ge1}\frac{|f_{-m}(\br k)|^2-|f_m(\br k)|^2}{m\hbar\omega},\notag\\
d_{z,s}(\br k)&=s h_z+M(\br k).
\label{eq:mass}
\end{align}
The second-order contribution adds
\begin{align}
H^{(2)}_{\mathrm{vV},s}-H^{(1)}_{\mathrm{vV},s}={}&\sum_{m\ne0}\frac{[[H_{s,-m},H_{s,0}],H_{s,m}]}{2(m\hbar\omega)^2}\notag\\
&+\sum_{\substack{m,n\ne0\\n\ne m}}\frac{[[H_{s,-m},H_{s,m-n}],H_{s,n}]}{3mn(\hbar\omega)^2}.
\label{eq:vv2}
\end{align}
The first-order Hamiltonian takes the form $H_{\mathrm{vV},s}^{(1)}=\br d_s\cdot\br\tau$, with $d_{x,s}=\mathrm{Re}\,f_0$, $d_{y,s}=-\mathrm{Im}\,f_0$, and $d_{z,s}$ given by Eq.~\eqref{eq:mass}. Its eigenenergies are $\varepsilon_{sn}=n|\br d_s|$ ($n=\pm1$). The expansion provides an interpretation of the optical mass, whereas the phase boundaries are determined from Eq.~\eqref{eq:ut}.

\section{Spin-selective Floquet topological phases}
\subsection{Optically induced topological transitions}
\begin{figure*}[t]
\centering\includegraphics[width=.90\textwidth]{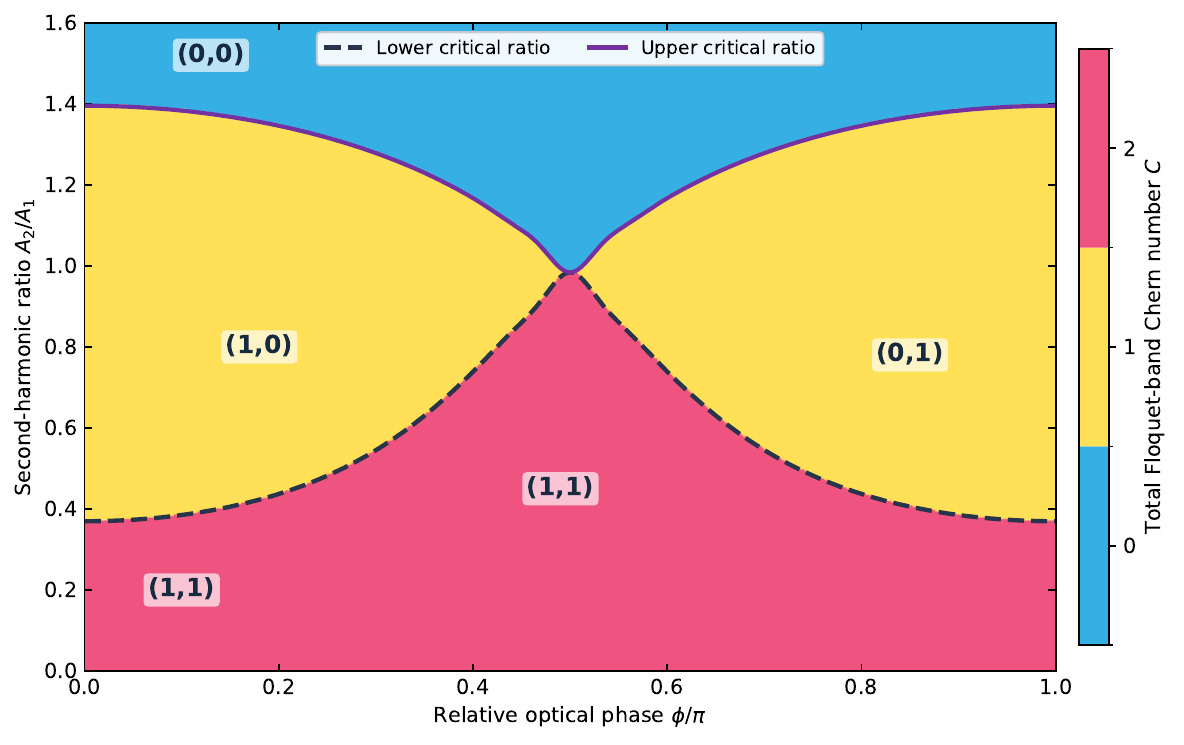}
\caption{\textbf{Optically controlled spin-selective Floquet phases.} Total Chern number $C=C_-+C_+$ as a function of relative phase $\phi$ and harmonic ratio $A_2/A_1$ at $A_1a=1.35$, $h_z/t=0.2$, and $\hbar\omega/t=6$, for counter-rotating harmonics. The spin-sector labels identify the channel responsible for the $C=1$ phases. Solid and dashed curves mark gap closings at the inequivalent valleys obtained from exact one-period evolution. The displayed interval is $0\le\phi\le\pi$; Chern indices apply only to gapped regions.}
\label{fig:phase}
\end{figure*}
We first examine how the topology of the honeycomb antiferromagnet can be tuned by varying the relative amplitude and phase of the two circularly polarized components. Figure~\ref{fig:phase} presents the Chern number phase diagram obtained from the exact one-period evolution operator. For small $r$, we find a topologically nontrivial phase with $C=2$ throughout the displayed phase interval. In this regime both conserved spin sectors carry a unit Chern number, $(C_-,C_+)=(1,1)$. Increasing the relative amplitude at $\phi=0$ results in two successive topological transitions, first to $C=1$ at $r\simeq0.37$ and subsequently to $C=0$ at $r\simeq1.40$. Thus, unlike a simultaneous transition of the two spin sectors, the bichromatic field allows us to selectively remove the topological contribution of one spin while retaining that of the other.

The origin of this sequence can be understood from the effective mass in Eq.~\eqref{eq:mass}. The staggered exchange contributes with opposite signs to the two spin blocks, whereas the light-induced mass $M(\br k)$ is spin independent to leading order. A closing of the effective gap at a valley where the off-diagonal hopping vanishes requires $M(K^{(\prime)};\phi,r)=-sh_z$. Since the Fourier amplitudes involve products of Bessel functions $J_n(A_1a)J_l(A_2a)e^{il\phi}$, the interference of processes with the same net harmonic allows the optical mass to be varied by changing either $r$ or $\phi$. The two spin blocks consequently reach their gap-closing conditions at different amplitudes. In the absence of staggered exchange, the blocks would be identical and this intermediate single-spin phase would not occur at the selected operating point.

An interesting feature of Fig.~\ref{fig:phase} is that the two yellow regions, although characterized by the same total Chern number $C=1$, have different spin character. For $\phi<\pi/2$ the nontrivial spin block is $s=-1$, whereas for $\phi>\pi/2$ it is $s=+1$. For instance, at $r=0.5$ one can switch from $(1,0)$ at $\phi=0$ to $(0,1)$ at $\phi=\pi$ by passing through the $(1,1)$ phase. The exchange of the active spin channel is consistent with the leading-order relation $M(K';\pi-\phi,r)=-M(K;\phi,r)$, which exchanges the valley mass-compensation conditions. This relation provides an effective-Hamiltonian interpretation rather than a proof of an exact dynamical symmetry.

We further find that the intermediate $C=1$ interval in $r$ becomes narrower as $\phi$ approaches $\pi/2$. The two critical curves meet at $r\simeq0.984$, where the gaps of opposite spin sectors close at opposite valleys. Along $\phi=\pi/2$, increasing $r$ through this point takes the system directly from $C=2$ to $C=0$. Four gapped spin-topological domains meet at the critical point, at which the Chern indices of the touching bands are undefined. 

\subsection{Chiral edge states and Floquet topology}
\begin{figure*}[t]
\centering\includegraphics[width=.98\textwidth]{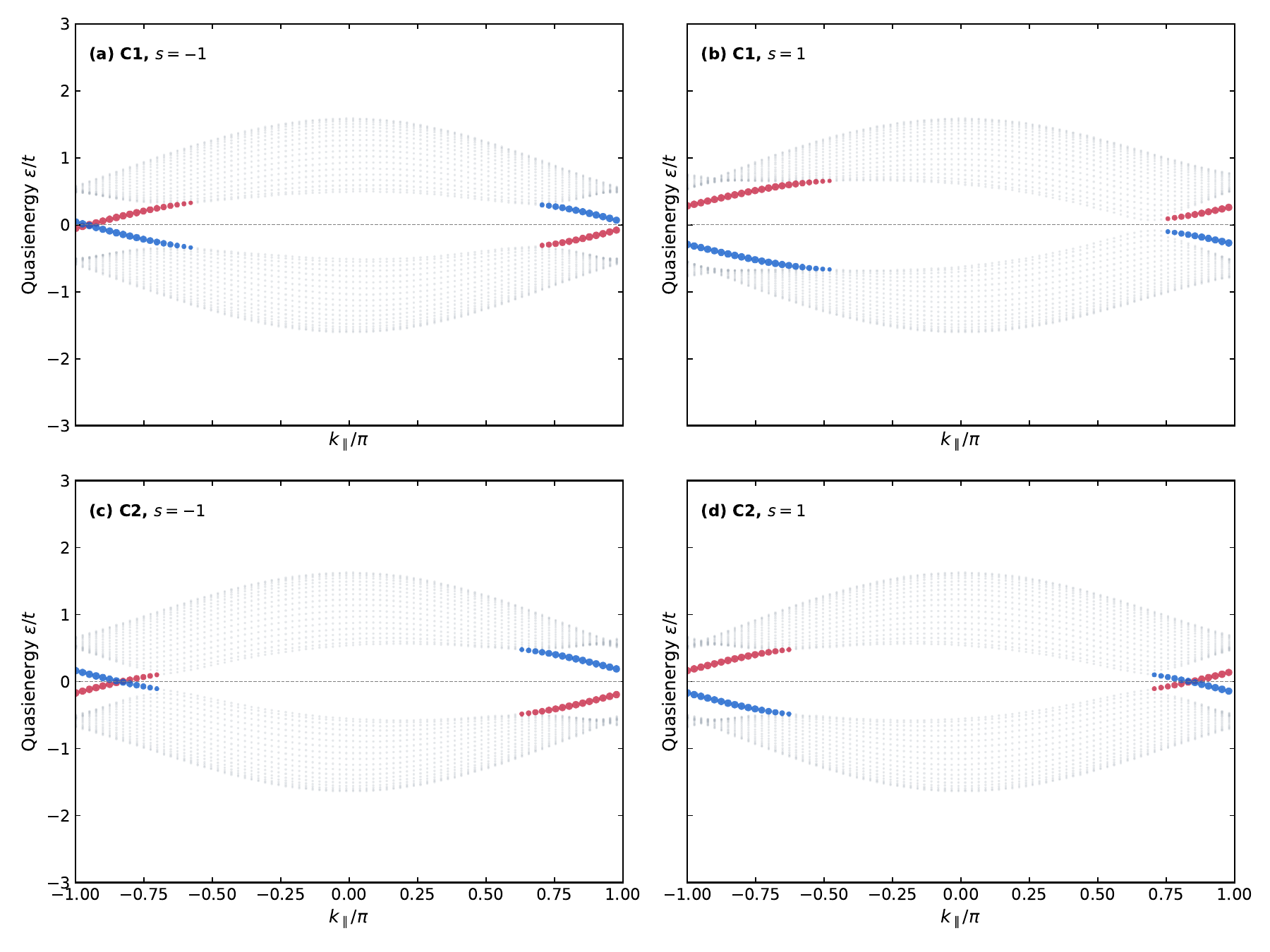}
\caption{\textbf{Spin-selective chiral boundary states in the full Floquet quasienergy zone.} Representative $C=1$ and $C=2$ phases at $r=0.5$ and $\phi=0$ and $\pi/2$, respectively. Red and blue mark states localized near opposite ribbon edges; gray denotes bulk-dominated states. A single spin sector carries a gap-traversing chiral mode in the $C=1$ state, whereas both spin sectors contribute in the $C=2$ state. Edge-localized branches without a gap traversal are nonchiral. The full zone $-3t\le\varepsilon\le3t$ is displayed.}
\label{fig:ribbon}
\end{figure*}
To elucidate the boundary manifestation of the transitions in Fig.~\ref{fig:phase}, we calculate the quasienergy spectrum of a honeycomb ribbon for two representative optical phases at fixed $r=0.5$. The results are shown in Fig.~\ref{fig:ribbon}, where red and blue identify states localized near opposite edges and gray denotes bulk-dominated states. We first consider the $C=1$ configuration at $\phi=0$. In Fig.~\ref{fig:ribbon}(a), corresponding to $s=-1$, the edge branches connect the lower and upper bulk bands across the central quasienergy gap. Their opposite slopes at opposite boundaries indicate counterpropagating states on the two edges of the ribbon. In contrast, the edge-localized states in the $s=+1$ sector do not connect the bulk quasienergy bands across the gap, indicating the absence of chiral edge modes, as evident from Fig.~\ref{fig:ribbon}(b). This difference between the two panels is in accordance with the spin Chern indices $(C_-,C_+)=(1,0)$; edge localization alone is not sufficient to identify a topological boundary mode. We now examine the effect of changing the relative optical phase to $\phi=\pi/2$, while keeping all other parameters unchanged. As shown in Figs.~\ref{fig:ribbon}(c) and \ref{fig:ribbon}(d), both spin sectors exhibit chiral edge states connecting the bulk quasienergy bands. In contrast to Fig.~\ref{fig:ribbon}(b), the emergence of a gap-traversing chiral mode in the $s=+1$ sector signifies an additional band inversion, driving the system from the $C=1$ to the $C=2$ topological phase. Owing to the conservation of $s_z$, the two co-propagating chiral channels at a given boundary retain their distinct spin character. These results demonstrate that the relative phase of the bichromatic light provides direct control over both the number and spin character of the chiral edge states.

\section{Spin-resolved electronic structure and Berry-curvature redistribution}
\subsection{Relative-phase-dependent spin bands}
\begin{figure*}[t]
\centering\includegraphics[width=.83\textwidth]{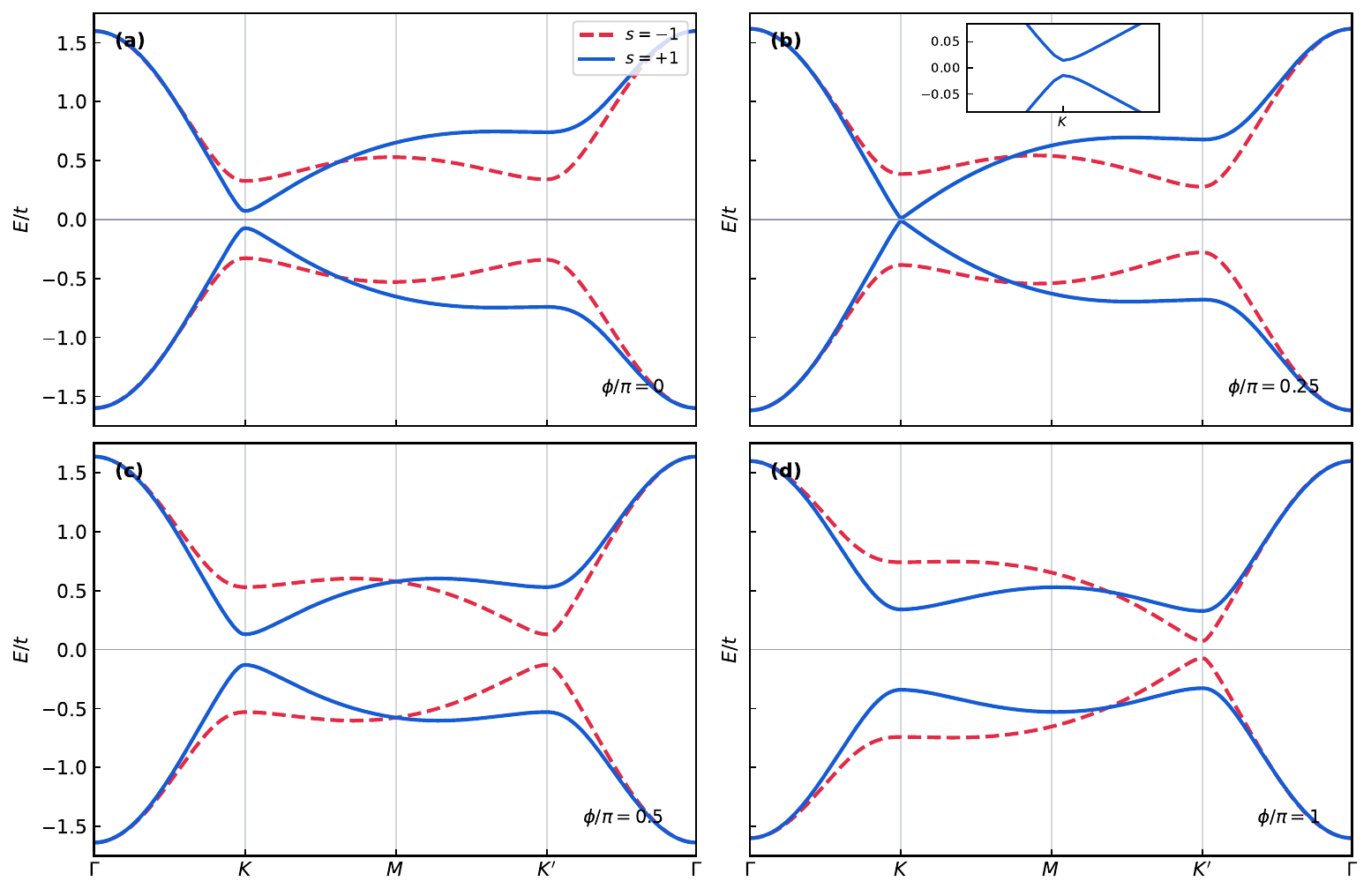}
\caption{\textbf{Spin-resolved effective band structures} at $\phi=0$, $\pi/4$, $\pi/2$, and $\pi$ in panels (a)--(d), respectively, for counter-rotating bichromatic light. Red dashed and blue solid dispersions denote the conserved $s=-1$ and $s=+1$ sectors, respectively, along $\Gamma$--$K$--$M$--$K'$--$\Gamma$. Parameters are $A_1a=1.35$, $A_2a=0.675$ ($r=0.5$), $h_z/t=0.2$, $\hbar\omega/t=6$, and $(\eta_1,\eta_2)=(+1,-1)$. The bands are calculated from the first-order effective Hamiltonian. The inset in panel (b) resolves the small finite valley gap.}
\label{fig:origbands}
\end{figure*}

Having established the spin-selective topological phases, we next examine the evolution of the spin-resolved electronic band structure under bichromatic illumination. Figure~\ref{fig:origbands} presents the effective band dispersions along the high-symmetry path $\Gamma$--$K$--$M$--$K'$--$\Gamma$ for different values of the relative optical phase $\phi$, with the harmonic amplitude ratio fixed at $r=0.5$. In the absence of illumination, the two spin sectors remain energetically degenerate, since the eigenenergies depend quadratically on the staggered exchange field. Bichromatic irradiation lifts this degeneracy through the interplay between the light-induced Floquet mass $M(\br k)$ and the staggered exchange field $sh_z$. Specifically, the interference term $2sh_zM(\br k)$ in the squared eigenenergy introduces a momentum-dependent spin splitting. Depending on the relative magnitude and sign of these mass contributions, the optical field can suppress the band gap in one spin sector while simultaneously enhancing it in the other. This spin-dependent modulation of the valley gaps provides the microscopic mechanism underlying the optically induced spin-selective topological transitions.

We first consider the band structure at $\phi=0$, shown in Fig.~\ref{fig:origbands}(a). The $s=+1$ sector (blue solid curves) exhibits a pronounced valley-dependent gap asymmetry, with a considerably smaller gap at $K$ than at $K'$. In contrast, the $s=-1$ sector (red dashed curves) maintains appreciable band gaps at both valleys. The resulting spin-dependent band topology is characterized by $(C_-,C_+)=(1,0)$, consistent with the phase diagram in Fig.~\ref{fig:phase}. Upon increasing the relative optical phase to $\phi=\pi/4$, the band gap at the $K$ valley in the $s=+1$ sector is further suppressed, bringing the system close to a topological phase transition, as shown in Fig.~\ref{fig:origbands}(b). As evident from the inset, the conduction and valence bands remain separated by a small but finite energy gap, indicating the proximity to a critical gap-closing point. Meanwhile, the $s=-1$ sector remains gapped, with a smaller gap at $K'$ than at $K$. This contrasting evolution of the valley gaps in the two spin sectors reflects the spin-dependent competition between the staggered exchange field and the light-induced Floquet mass.

Upon further increasing the relative optical phase to $\phi=\pi/2$, the band gap at the $K$ valley in the $s=+1$ sector reopens following the band inversion, as shown in Fig.~\ref{fig:origbands}(c). Interestingly, the minimum valley gaps of the two spin sectors are now located at opposite valleys, namely, $K$ for $s=+1$ and $K'$ for $s=-1$. The additional band inversion in the $s=+1$ sector renders both spin sectors topologically nontrivial, with $(C_-,C_+)=(1,1)$, resulting in a total Chern number of $C=2$. In contrast, for $\phi=\pi$, the band gap at the $K'$ valley is substantially reduced in the $s=-1$ sector, as evident from Fig.~\ref{fig:origbands}(d), while the nontrivial topology is carried exclusively by the $s=+1$ sector, yielding $(C_-,C_+)=(0,1)$. A comparison between Figs.~\ref{fig:origbands}(a) and \ref{fig:origbands}(d) reveals an interchange of the spin-dependent valley-gap hierarchy. Remarkably, although both configurations are characterized by the same total Chern number $C=1$, their underlying spin-resolved topologies are distinct. This demonstrates that the relative optical phase provides an additional degree of freedom for controlling the spin character of the topologically nontrivial bands without altering the total Chern number between these two configurations. The bands in Fig.~\ref{fig:origbands} are obtained from the first-order effective Hamiltonian, whereas the transition lines in Fig.~\ref{fig:phase} follow from the exact evolution. Higher-order corrections can shift the critical phase; the magnitude of a gap in the plotted dispersion by itself does not determine the sign of the mass. To establish the relation between these gap changes and the band inversions, we next examine the corresponding Berry-curvature distributions.

\subsection{Momentum-space curvature textures}
\begin{figure*}[t]
\centering\includegraphics[width=.87\textwidth]{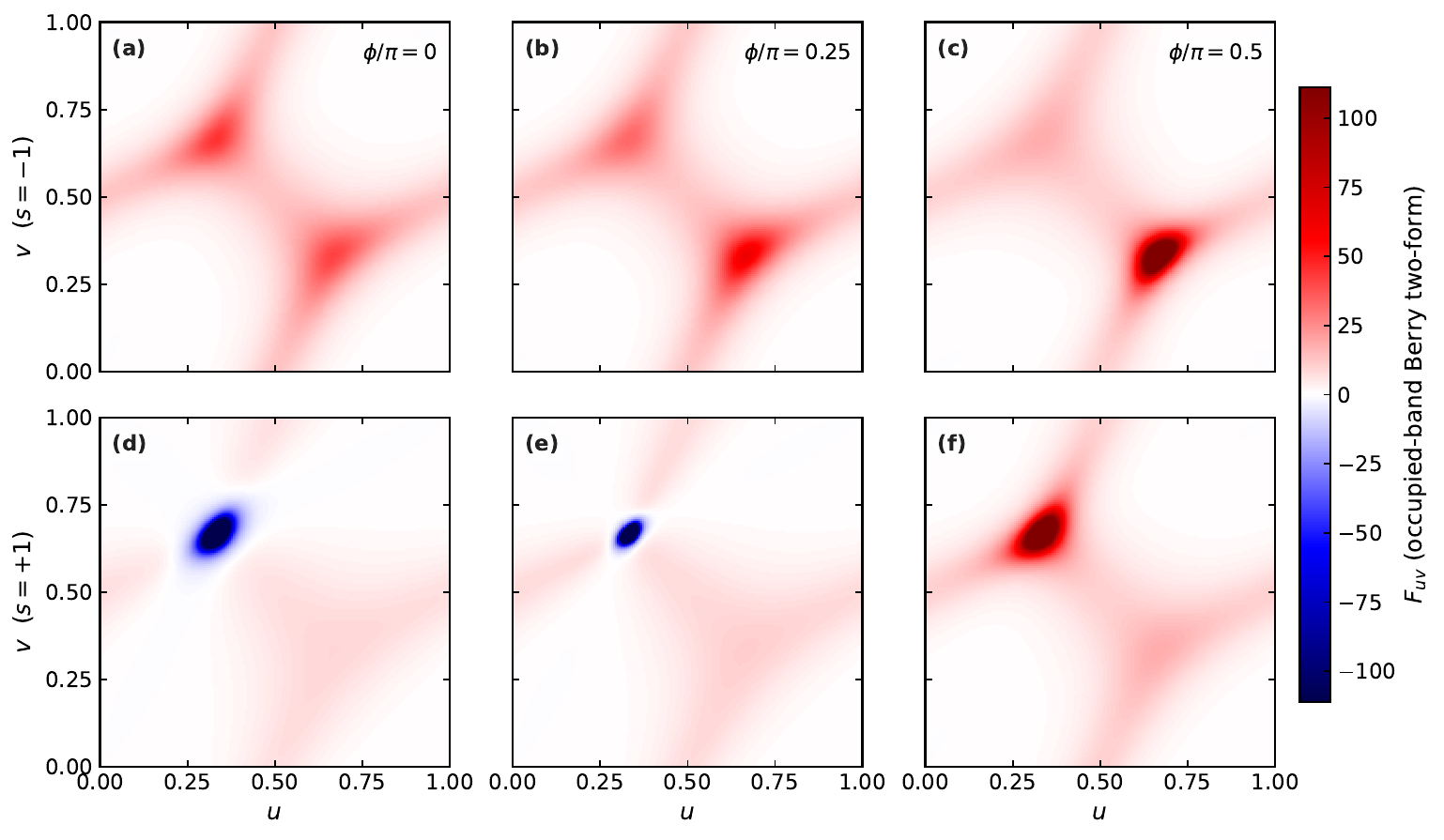}
\caption{\textbf{Spin-resolved Berry-curvature two-form} $F_{uv}$ of the occupied effective bands in a reciprocal primitive cell. Columns (a,d), (b,e), and (c,f) correspond to $\phi=0$, $\pi/4$, and $\pi/2$; upper and lower rows represent $s=-1$ and $s=+1$. The primitive-cell valley centers are $K=(1/3,2/3)$ and $K'=(2/3,1/3)$. The color range visualizes momentum-space curvature, not a separately conserved valley Chern number. The full-cell curvature integral determines the spin-sector Chern index.}
\label{fig:origberry}
\end{figure*}
For the two-band Hamiltonian, the Berry curvature of the lower band is
\begin{equation}
\Omega_{s,-}(\br k)=\frac{\br d_s\cdot(\partial_{k_x}\br d_s\times\partial_{k_y}\br d_s)}{2|\br d_s|^3},
\qquad \Omega_{s,+}=-\Omega_{s,-}.
\label{eq:berry}
\end{equation}
Substituting the light-dressed components of the first-order Hamiltonian into Eq.~\eqref{eq:berry}, we obtain
\begin{align}
\Omega_{s,-}(\br k)&=\frac{\mathcal B_s(\br k)}{2[|f_0|^2+D_s^2]^{3/2}},\label{eq:berryexplicit}\\
\mathcal B_s&=\operatorname{Im}\bigl\{f_0^*[(\partial_x f_0)(\partial_y M)\notag\\
&\quad -(\partial_y f_0)(\partial_x M)]\bigr\}\notag\\
&\quad-D_s\operatorname{Im}[(\partial_x f_0)^*\partial_y f_0],
\end{align}
where $D_s=sh_z+M(\br k)$ and $\partial_i\equiv\partial/\partial k_i$. The first two terms in $\mathcal B_s$ arise from the momentum dependence of the optical mass, while the last term couples the mass to the momentum-space variation of the light-dressed hopping. At a valley where $f_0$ vanishes, the first two terms vanish and the curvature is proportional to $\operatorname{sgn}(D_s)/|D_s|^2$, for a fixed nonzero hopping Jacobian, with a proportionality sign determined by that Jacobian. Thus, as the gap decreases, the curvature can become strongly localized; upon inversion of the mass its sign reverses. 

Having examined the spin-resolved band structures, we now investigate how the relative optical phase modifies the Berry-curvature distribution of the occupied bands. Figure~\ref{fig:origberry} illustrates the evolution of the spin-resolved Berry curvature in the reciprocal primitive cell for three representative values of $\phi$. The upper panels correspond to the $s=-1$ sector, whereas the lower panels represent the $s=+1$ sector.

We first consider the $s=-1$ sector at $\phi=0$, as shown in Fig.~\ref{fig:origberry}(a). The Berry curvature exhibits predominantly positive contributions in the vicinity of both $K$ and $K'$ valleys. These contributions reinforce each other upon integration over the reciprocal primitive cell, yielding a nonzero Chern number $C_-=1$. The emergence of finite Berry curvature around the two inequivalent valleys originates from the interplay between the light-induced Floquet mass and the staggered exchange field. Upon increasing the relative optical phase to $\phi=\pi/4$, the Berry curvature undergoes a noticeable redistribution in momentum space, as shown in Fig.~\ref{fig:origberry}(b). In particular, the positive Berry curvature becomes increasingly concentrated around the $K'$ valley, whereas its magnitude around $K$ is comparatively reduced. This redistribution can be understood from the phase-dependent modification of the valley gaps discussed in Fig.~\ref{fig:origbands}(b). The reduction of the effective Dirac mass around $K'$ enhances the local Berry curvature, consistent with its inverse-square dependence on the valley mass following Eq.~\eqref{eq:berryexplicit}.

Upon further increasing the relative optical phase to $\phi=\pi/2$, the Berry curvature remains predominantly positive around both valleys, as evident from Fig.~\ref{fig:origberry}(c). Although the magnitude and spatial distribution of the Berry curvature evolve with the relative phase, its integrated flux remains unchanged, preserving the nontrivial Chern number $C_-=1$. This indicates that the optical field can substantially modify the quantum geometry of the occupied band without necessarily inducing a topological phase transition in this spin sector. We next turn our attention to the $s=+1$ sector, which exhibits a qualitatively different evolution under bichromatic irradiation. For $\phi=0$, the Berry curvature acquires opposite signs around the two inequivalent valleys, being negative near $K$ and positive near $K'$, as shown in Fig.~\ref{fig:origberry}(d). Consequently, the Berry-curvature contributions compensate upon integration over the entire reciprocal primitive cell, resulting in a vanishing Chern number $C_+=0$. Despite the presence of appreciable local Berry curvature, this spin sector therefore remains topologically trivial. Together with the nontrivial topology of the $s=-1$ sector, this configuration gives rise to the $C=1$ phase identified in Fig.~\ref{fig:phase}.

Increasing the relative optical phase to $\phi=\pi/4$ leads to a pronounced localization of the negative Berry curvature around the $K$ valley, as shown in Fig.~\ref{fig:origberry}(e). This behavior is directly associated with the substantial reduction of the corresponding valley gap observed in Fig.~\ref{fig:origbands}(b). As the effective Dirac mass approaches zero, the Berry curvature becomes increasingly concentrated in the vicinity of the valley, signaling proximity to a topological phase transition. However, the enhancement of the local Berry-curvature magnitude does not necessarily imply an increase in the integrated Berry flux, since the latter depends on both the magnitude and momentum-space extent of the curvature distribution.

A qualitatively distinct Berry-curvature distribution emerges upon further increasing the relative optical phase to $\phi=\pi/2$, as shown in Fig.~\ref{fig:origberry}(f). In particular, the Berry curvature around the $K$ valley reverses its sign from negative to positive, while the contribution around $K'$ remains positive. This sign reversal originates from the inversion of the effective valley mass and the subsequent reopening of the band gap, consistent with the electronic band structure presented in Fig.~\ref{fig:origbands}(c). As a result, the Berry-curvature contributions from the two valleys reinforce rather than compensate each other, yielding a nontrivial Chern number $C_+=1$. Since the $s=-1$ sector also retains its nontrivial topology, the system undergoes a transition from the $C=1$ to the $C=2$ phase. This observation is further corroborated by the emergence of an additional chiral edge channel in Fig.~\ref{fig:ribbon}.

A comparison between the upper and lower panels of Fig.~\ref{fig:origberry} reveals the distinctly different roles of the relative optical phase in the two spin sectors. While the $s=-1$ sector primarily exhibits a redistribution of Berry curvature without a change in its Chern number, the $s=+1$ sector undergoes a reversal of the Berry-curvature sign around the $K$ valley, accompanied by a topological phase transition. These results establish a direct correspondence between the optically induced reconstruction of the spin-dependent valley gaps, the redistribution of Berry curvature, and the resulting spin-selective band topology. Furthermore, since the Berry-curvature contributions from the two spin sectors are distributed over different excitation energies, their relative contributions to the transverse transport coefficients can be controlled by varying the chemical potential and temperature. Having established the optical tunability of the spin-resolved Berry curvature and band topology, we next investigate their manifestations in the anomalous Hall, Nernst, and thermal Hall responses.

\section{Anomalous Hall, Nernst, and thermal Hall response under bichromatic control}
\label{sec:transport}

\subsection{Intrinsic thermal transport formalism}

Having established the optical tunability of the spin-resolved band topology and Berry-curvature distribution, we now investigate their manifestations in the anomalous transverse transport properties of the honeycomb antiferromagnet. Since the Hamiltonian satisfies $[H,s_z]=0$, the contributions from the two spin sectors can be evaluated independently. Within the semiclassical Berry-curvature formalism~\cite{Xiao2010}, we calculate the intrinsic anomalous transverse response using the eigenenergies and Berry curvatures of the first-order effective Floquet Hamiltonian. The occupation of the light-dressed electronic states is described by the Fermi--Dirac distribution,
\begin{equation}
f_{sn}(\br k)=
\left[
1+\exp\left(\frac{\varepsilon_{sn}(\br k)-\mu}{\kb T}\right)
\right]^{-1},
\end{equation}
where $\mu$ is the chemical potential, $T$ is the temperature, and $n=\pm$ denotes the upper and lower bands, respectively. Hereafter, $e>0$ denotes the magnitude of the electronic charge. The equilibrium occupation approximation employed here enables us to isolate the intrinsic contributions arising from the quantum geometry of the effective Floquet bands. The intrinsic anomalous Hall conductivity originates from the Berry-curvature-induced anomalous velocity of electrons in the presence of an external electric field~\cite{Xiao2010}. For a given spin sector $s$, the anomalous Hall conductivity is given by
\begin{equation}
\sigma_{xy,s}
=-\frac{e^2}{\hbar}\sum_n
\int_{\BZ}\frac{d^2k}{(2\pi)^2}\,
\Omega_{sn}f_{sn}.
\label{eq:ahc}
\end{equation}
The total anomalous Hall conductivity is obtained by summing over the two spin sectors, $\sigma_{xy}=\sum_s\sigma_{xy,s}$. In the zero-temperature limit, when the chemical potential lies within the global insulating gap, the lower bands are completely occupied, whereas the upper bands remain empty. Under these conditions, Eq.~\eqref{eq:ahc} reduces to
\begin{equation}
\sigma_{xy}
=-\frac{e^2}{h}\sum_s C_s
=-C\frac{e^2}{h},
\end{equation}
where $C_s$ denotes the Chern number of the occupied effective band in the corresponding spin sector. This quantization establishes a direct correspondence between the intrinsic Hall response and the underlying band topology. At finite temperatures or upon tuning the chemical potential outside the insulating gap, the occupation of the electronic states is modified. Since the Berry curvatures of the upper and lower bands satisfy $\Omega_{s,+}=-\Omega_{s,-}$, their contributions enter the Hall conductivity with opposite signs. The resulting occupation-dependent redistribution of Berry-curvature contributions leads to deviations from the topologically quantized Hall response.

In addition to the transverse charge response induced by an electric field, the Berry curvature gives rise to a transverse charge current in the presence of a longitudinal temperature gradient, commonly referred to as the anomalous Nernst effect. After incorporating the orbital-magnetization correction, the intrinsic anomalous Nernst conductivity can be expressed as~\cite{XiaoYao2006}
\begin{align}
\alpha_{xy,s}
&=\frac{e\kb}{\hbar}\sum_n
\int_{\BZ}\frac{d^2k}{(2\pi)^2}\,
\Omega_{sn}{\cal S}(f_{sn}),\\
{\cal S}(f)
&=-f\ln f-(1-f)\ln(1-f),
\label{eq:entropy}
\end{align}
where ${\cal S}(f)$ represents the dimensionless entropy associated with an electronic state. Introducing the dimensionless energy variable $x=(\varepsilon-\mu)/(\kb T)$, the entropy function can equivalently be expressed as ${\cal S}(f)=xf+\ln(1+e^{-x})$.

Unlike the anomalous Hall conductivity, which is governed by the occupation-weighted Berry curvature, the anomalous Nernst conductivity is determined by its entropy-weighted counterpart. Since the entropy function vanishes for both completely occupied and empty electronic states, the dominant contribution to the anomalous Nernst response originates from states within a narrow energy window of the order of $\kb T$ around the chemical potential. Consequently, $\alpha_{xy,s}$ is particularly sensitive to the energy-dependent distribution of Berry curvature in the vicinity of the Fermi level. In the zero-temperature insulating limit, the anomalous Nernst conductivity vanishes irrespective of the Chern number of the occupied bands.

We next consider the intrinsic thermal Hall conductivity, which characterizes the transverse heat current generated by a longitudinal temperature gradient. In the absence of an external electric field, the intrinsic thermal Hall conductivity, including the energy-magnetization correction, is given by~\cite{Luttinger1964,Qin2011}
\begin{align}
\frac{\kappa_{xy,s}^{(0)}}{T}
&=-\frac{\kb^2}{\hbar}\sum_n
\int_{\BZ}\frac{d^2k}{(2\pi)^2}\,
\Omega_{sn}c_2(f_{sn}),\\
c_2(f)
&=\int_0^f du\,
\ln^2\left(\frac{1-u}{u}\right),
\end{align}
where the weighting function $c_2(f)$ satisfies the limiting conditions $c_2(0)=0$ and $c_2(1)=\pi^2/3$. In contrast to the entropy function entering the anomalous Nernst conductivity, $c_2(f)$ remains finite for completely occupied electronic states. Consequently, the normalized thermal Hall conductivity $\kappa_{xy,s}^{(0)}/T$ can retain a finite contribution from fully occupied topologically nontrivial bands, even in the zero-temperature limit. It is important to distinguish the thermal Hall conductivity evaluated at zero electric field, $\kappa_{xy}^{(0)}$, from that measured under open-circuit conditions, for which an additional correction involving the electrical and thermoelectric transport tensors is required. Throughout the following discussion and the corresponding figures, we use the notation $\kappa_{xy}$ to denote $\kappa_{xy}^{(0)}$.

The relationship between the anomalous Hall, Nernst, and thermal Hall conductivities can be further elucidated by introducing the zero-temperature energy-resolved Hall conductivity, $\Sigma_s(E)=\sigma_{xy,s}(E,0)$. The corresponding energy moments are defined as
\begin{equation}
L_{j,s}
=\int dE\,(E-\mu)^j
\left[-\frac{\partial f_F(E)}{\partial E}\right]
\Sigma_s(E),
\end{equation}
where $f_F(E)$ denotes the Fermi--Dirac distribution. Upon integration by parts, the intrinsic anomalous transverse transport coefficients can be expressed in terms of the zeroth, first, and second energy moments as
\begin{align}
\sigma_{xy,s}&=L_{0,s},\\
\alpha_{xy,s}&=-\frac{L_{1,s}}{eT},\\
\kappa_{xy,s}^{(0)}&=\frac{L_{2,s}}{e^2T}.
\end{align}
These expressions provide a unified description of the three anomalous transverse responses in terms of the energy-dependent Hall conductivity. While the zeroth moment determines the transverse electrical response, the first and second moments govern the thermoelectric and thermal responses, respectively. The distinct energy weightings imply that the three transport coefficients probe complementary aspects of the Berry-curvature distribution of the light-dressed bands.

In the low-temperature regime, provided that $\Sigma_s(E)$ varies smoothly within the thermally accessible energy window around the chemical potential, the Sommerfeld expansion yields the anomalous Mott and Wiedemann--Franz relations~\cite{JonsonMahan1980,Maryam2026},
\begin{align}
\alpha_{xy,s}
&\simeq-\frac{\pi^2\kb^2T}{3e}
\frac{\partial\Sigma_s(\mu)}{\partial\mu},\\
\frac{\kappa_{xy,s}^{(0)}}{T}
&\simeq\frac{\pi^2\kb^2}{3e^2}
\Sigma_s(\mu).
\end{align}
The anomalous Mott relation establishes a direct connection between the Nernst response and the chemical-potential dependence of the anomalous Hall conductivity. Accordingly, pronounced anomalous Nernst responses are expected in energy regions where the Hall conductivity exhibits rapid variations, particularly near band edges associated with enhanced Berry curvature. On the other hand, the anomalous Wiedemann--Franz relation connects the normalized thermal Hall conductivity to the anomalous Hall conductivity through the universal Lorenz number, $\mathcal{L}_0=\pi^2\kb^2/(3e^2)$.

When the chemical potential lies within the global insulating gap, the zero-temperature anomalous Hall conductivity exhibits a quantized plateau and becomes independent of the chemical potential. Consequently, the anomalous Nernst conductivity vanishes, whereas the normalized thermal Hall conductivity approaches the quantized value
\begin{equation}
\lim_{T\rightarrow0}
\frac{\kappa_{xy}^{(0)}}{T}
=-\frac{\pi^2\kb^2}{3h}C.
\end{equation}
Thus, both the anomalous Hall conductivity and the low-temperature normalized thermal Hall conductivity provide direct signatures of the Chern topology of the occupied effective Floquet bands. The anomalous Nernst conductivity, in contrast, probes the energy-dependent redistribution of Berry curvature beyond the information contained in the Chern number.

Furthermore, owing to the conservation of $s_z$, the anomalous transverse transport coefficients can be decomposed into their respective spin contributions according to
\begin{equation}
X=X_-+X_+,\qquad
X\in\{\sigma_{xy},\alpha_{xy},\kappa_{xy}^{(0)}\}.
\end{equation}
While the sum of the individual spin contributions determines the total anomalous transverse response, their difference quantifies the spin selectivity of the corresponding transport process. For the electrical and thermoelectric responses, the associated spin-angular-momentum transport coefficients are given by
\begin{align}
\sigma_{xy}^{\mathrm{spin}}
&=-\frac{\hbar}{2e}
\left(\sigma_{xy,+}-\sigma_{xy,-}\right),\\
\alpha_{xy}^{\mathrm{spin}}
&=-\frac{\hbar}{2e}
\left(\alpha_{xy,+}-\alpha_{xy,-}\right),
\end{align}
where the negative prefactor accounts for the electronic charge $-e$. In contrast, the difference between the spin-resolved thermal Hall conductivities directly characterizes the imbalance in transverse heat transport between the two spin sectors and therefore requires no analogous charge-to-spin-current conversion.

The above formulation provides a framework for investigating how the optically induced reconstruction of the spin-dependent band gaps and Berry-curvature distributions manifests itself in the anomalous transverse transport properties. In the following, we examine the dependence of the Hall, Nernst, and thermal Hall conductivities on the chemical potential, relative optical phase, and polarization configuration of the applied bichromatic field, with particular emphasis on their spin- and valley-resolved characteristics across distinct topological phases.

\subsection{Optical control of anomalous transverse response}
\begin{figure*}[t]
\centering\includegraphics[width=.92\textwidth]{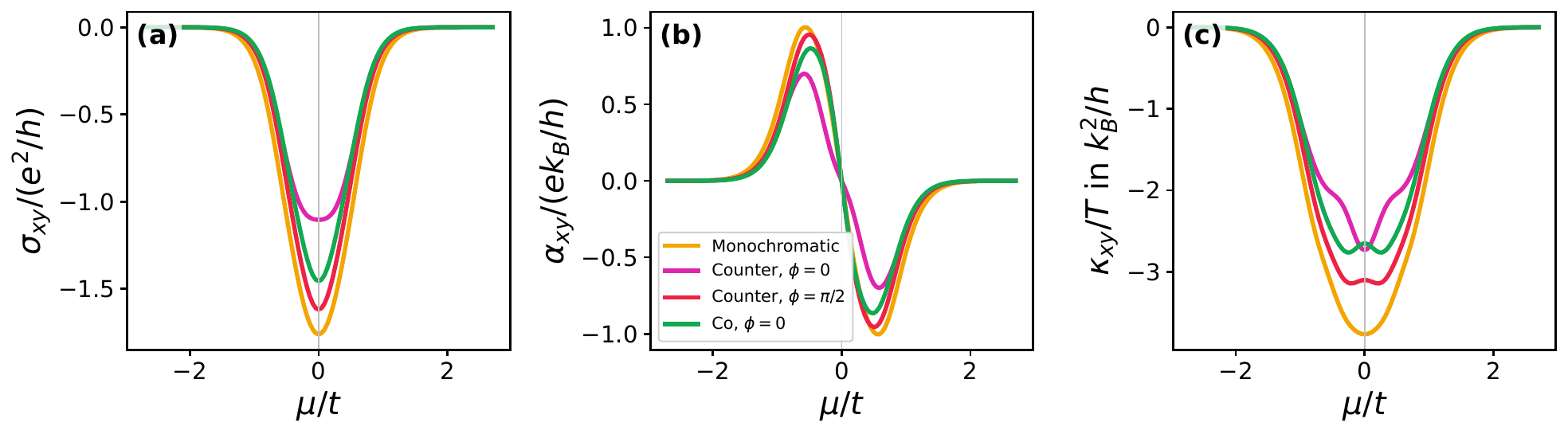}
 \caption{\textbf{Optical-protocol dependence of intrinsic effective-band transverse response.} (a) Anomalous Hall, (b) anomalous Nernst, and (c) thermal Hall coefficient divided by temperature versus $\mu/t$ at $\kb T/t=0.15$. Curves compare monochromatic, counter-rotating ($\phi=0,\pi/2$), and co-rotating ($\phi=0$) fields. The corresponding reference Chern sectors are $C=2,1,2,2$, respectively. Curves use equilibrium occupations of the effective static bands.}
 \label{fig:protocol-transport}
\end{figure*}
Having established the optical control of the spin-resolved band topology and Berry-curvature distribution, we now investigate their manifestations in the anomalous transverse transport properties. Figure~\ref{fig:protocol-transport} presents the anomalous Hall, Nernst, and thermal Hall conductivities as functions of the chemical potential for monochromatic circularly polarized light and three distinct bichromatic configurations at a fixed temperature of $\kb T/t=0.15$. Among these configurations, the counter-rotating bichromatic field with $\phi=0$ realizes the $C=1$ topological phase, whereas the monochromatic field, the counter-rotating field with $\phi=\pi/2$, and the co-rotating field with $\phi=0$ correspond to the $C=2$ phase. Such a comparison enables us to distinguish the transport signatures associated with changes in the band topology from those arising from the redistribution of Berry curvature within the same topological phase.

We first examine the anomalous Hall conductivity, $\sigma_{xy}$, as shown in Fig.~\ref{fig:protocol-transport}(a). For all four optical configurations, the Hall conductivity exhibits negative values in the vicinity of charge neutrality and gradually approaches zero as the chemical potential is shifted toward higher electron or hole doping. The monochromatic field produces the largest Hall response near charge neutrality, with a magnitude of approximately $1.8e^2/h$. In contrast, the application of counter-rotating bichromatic light with $\phi=0$ substantially suppresses the Hall response, reducing its magnitude to approximately $1.1e^2/h$. This suppression is consistent with the transition from the $C=2$ to the $C=1$ phase, accompanied by the loss of the nontrivial topology in one of the spin sectors, as discussed in Sec.~III. Upon increasing the relative phase of the counter-rotating field to $\phi=\pi/2$, the magnitude of the Hall conductivity increases again, reflecting the restoration of nontrivial topology in both spin sectors.

Interestingly, although the monochromatic, counter-rotating ($\phi=\pi/2$), and co-rotating ($\phi=0$) configurations are characterized by the same Chern number, their Hall conductivities exhibit considerably different chemical-potential dependences. In particular, the co-rotating configuration yields a smaller Hall magnitude near charge neutrality than the other two $C=2$ configurations. This distinction originates from the different energy distributions of Berry curvature induced by the respective optical fields. At the finite temperature considered here, the Hall conductivity is not strictly quantized, since thermal excitations modify the occupation of the light-dressed electronic bands.

To understand the chemical-potential dependence of the Hall conductivity, we combine the contributions from the upper and lower bands of each spin sector. Using the relation $\Omega_{s,+}=-\Omega_{s,-}$ and defining $E_s=|\br d_s|$, the Berry-curvature contribution to the Hall conductivity is weighted by the occupation difference $f_F(-E_s)-f_F(E_s)$, where the chemical potential is incorporated into the Fermi--Dirac distribution. In the zero-temperature limit, this occupation difference equals unity for $E_s>|\mu|$ and vanishes for $E_s<|\mu|$. Consequently, increasing the electron or hole doping progressively suppresses the contributions from low-energy electronic states, particularly those associated with narrow valley gaps and strongly localized Berry curvature. At finite temperatures, thermal broadening further modifies this occupation-dependent weighting. Therefore, while the Chern number determines the Hall response of the completely occupied lower bands, the evolution of $\sigma_{xy}$ away from the insulating regime is governed by the energy-dependent distribution of Berry curvature. This explains the distinct Hall responses obtained for optical configurations belonging to the same Chern phase.

We next turn our attention to the anomalous Nernst conductivity, $\alpha_{xy}$, presented in Fig.~\ref{fig:protocol-transport}(b). In contrast to the anomalous Hall conductivity, the Nernst response exhibits an antisymmetric dependence on the chemical potential, characterized by positive extrema in the hole-doped regime and negative extrema in the electron-doped regime. For all optical configurations, the anomalous Nernst conductivity vanishes at charge neutrality. This behavior follows from the symmetric energy spectrum $\varepsilon_{s,\pm}=\pm E_s$ and the opposite Berry curvatures of the upper and lower bands. At $\mu=0$, the entropy weights of the two bands become identical, resulting in an exact cancellation of their contributions to the anomalous Nernst conductivity. Away from charge neutrality, this cancellation is lifted owing to the unequal entropy weights of the two bands, giving rise to a finite transverse thermoelectric response.

The pronounced extrema in the anomalous Nernst conductivity occur in the chemical-potential regions where the anomalous Hall conductivity exhibits rapid variations. This behavior is consistent with the anomalous Mott relation, which connects the low-temperature Nernst conductivity to the chemical-potential derivative of the zero-temperature Hall conductivity. However, at the finite temperature considered here, the magnitude of the response is determined by the full entropy-weighted Berry-curvature integral. As shown in Fig.~\ref{fig:protocol-transport}(b), the monochromatic field produces a pronounced anomalous Nernst response with a maximum magnitude close to $e\kb/h$, whereas the counter-rotating bichromatic field with $\phi=0$ yields comparatively weaker extrema of approximately $0.7e\kb/h$. The reduction in the Nernst response cannot be attributed solely to the change in the total Chern number. In particular, the Berry-curvature contributions of opposite signs in the topologically trivial spin sector need not compensate under finite-doping conditions, owing to their different energy distributions and entropy weights. The anomalous Nernst conductivity thus provides additional information about the reconstruction of the electronic band geometry that is not directly accessible from the Chern number alone.

Finally, we examine the normalized thermal Hall conductivity, $\kappa_{xy}/T$, as shown in Fig.~\ref{fig:protocol-transport}(c). Unlike the anomalous Nernst conductivity, the thermal Hall response remains finite at charge neutrality and exhibits an even dependence on the chemical potential, similar to the anomalous Hall conductivity. Among the optical configurations considered, the monochromatic field produces the largest negative thermal Hall response near charge neutrality, reaching approximately $-3.8\kb^2/h$. The counter-rotating and co-rotating bichromatic configurations, on the other hand, exhibit comparatively suppressed magnitudes and distinct structures in the vicinity of charge neutrality. These differences reflect the sensitivity of the thermal Hall conductivity to the optical reconstruction of the spin-dependent band gaps and the associated Berry-curvature distributions.

The contrasting chemical-potential dependences of the anomalous Nernst and thermal Hall conductivities can be understood from their respective energy moments of the zero-temperature Hall conductivity. While the anomalous Nernst response is governed by the first energy moment, which assigns opposite signs to contributions from electronic states above and below the chemical potential, the thermal Hall response is determined by the second energy moment, involving the positive-definite weighting factor $(E-\mu)^2$. Consequently, the thermal Hall conductivity probes the energy distribution of Berry curvature over a broader thermally accessible region and can remain finite even when the anomalous Nernst conductivity vanishes. In the low-temperature insulating limit, the normalized thermal Hall conductivity approaches the Chern-number-dependent quantized value dictated by the anomalous Wiedemann--Franz relation. At elevated temperatures, however, the occupation of thermally accessible states leads to deviations from this quantized limit.

\subsection{Spin-selective response in $C=\pm1$ and $C=\pm2$ phases}
\begin{figure*}[t]
\centering\includegraphics[width=.93\textwidth]{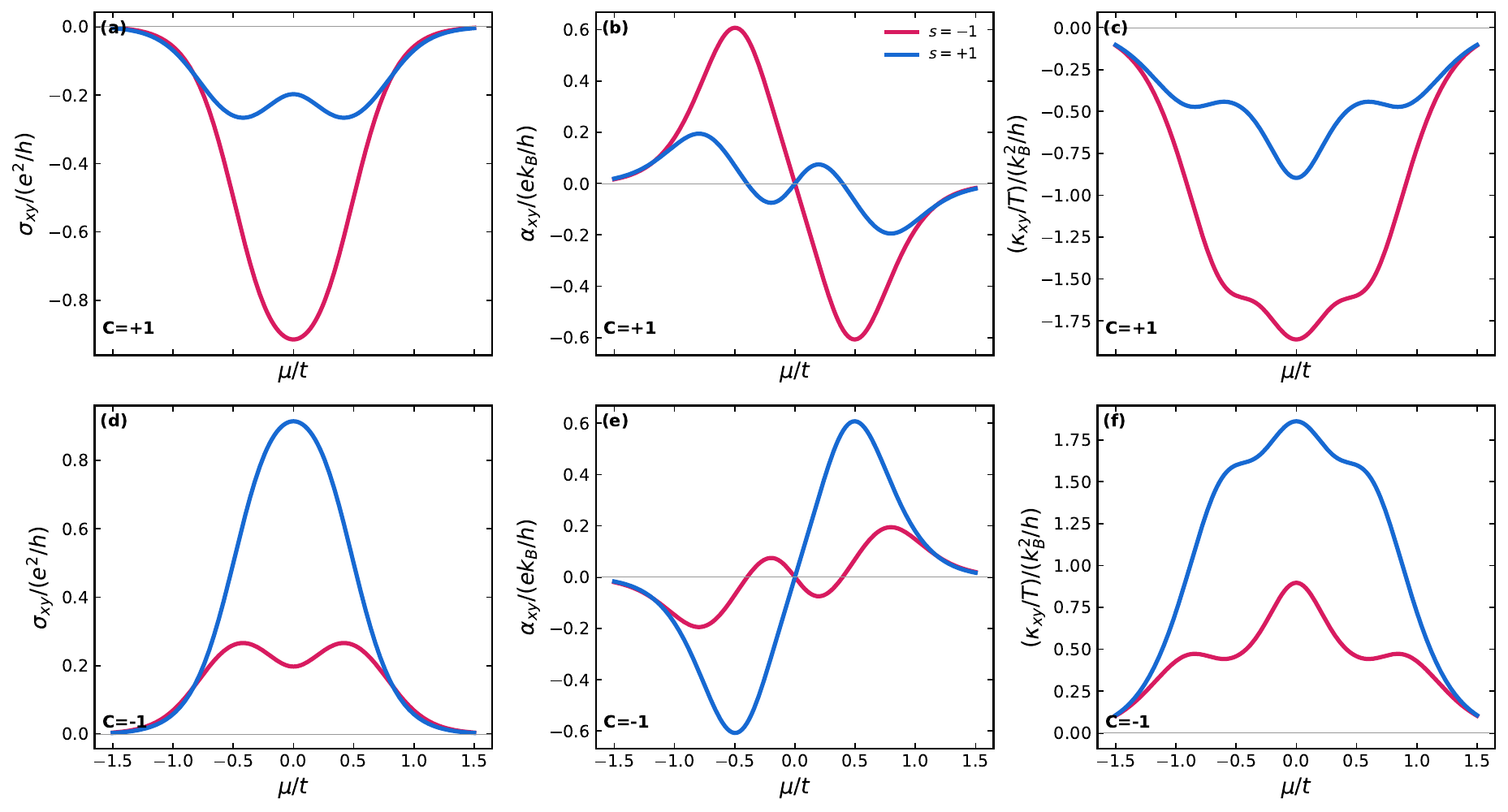}
 \caption{\textbf{Spin-resolved effective-band transport in singly topological phases.} Panels (a)--(c) refer to $C=+1$, with $(C_-,C_+)=(1,0)$; (d)--(f) refer to $C=-1$, with $(C_-,C_+)=(0,-1)$. Columns display $\sigma_{xy}$, $\alpha_{xy}$, and $\kappa_{xy}/T$, respectively, versus $\mu/t$ at $\kb T/t=0.15$. The two spin-sector curves show how finite-doping Berry curvature differs even when one occupied-band spin index vanishes.}
 \label{fig:spin1-transport}
\end{figure*}

Figure~\ref{fig:spin1-transport} illustrates the spin-resolved anomalous transverse transport characteristics of the $|C|=1$ topological phases, where the nontrivial band topology is carried exclusively by one of the two conserved spin sectors. Unlike the $|C|=2$ phases, the nontrivial topology in these configurations is associated with only one of the two conserved spin sectors. Consequently, the spin-resolved transport coefficients provide a direct means of identifying the spin sector responsible for the dominant transverse response and examining the contribution of the topologically trivial sector under finite-temperature and finite-doping conditions.

In the $C=+1$ phase, characterized by the spin-resolved Chern indices $(C_-,C_+)=(1,0)$, the anomalous Hall response is dominated by the topologically nontrivial $s=-1$ sector (red curve), exhibiting a pronounced minimum of approximately $-0.9e^2/h$ near charge neutrality, as evident from Fig.~\ref{fig:spin1-transport}(a). In contrast, the $s=+1$ sector (blue curve) exhibits a comparatively weaker Hall response, characterized by two off-center minima located symmetrically about $\mu=0$. Interestingly, despite its vanishing Chern number, the $s=+1$ sector develops a finite anomalous Hall conductivity. This behavior can be understood from the Berry-curvature distribution presented in Fig.~\ref{fig:origberry}(d), where contributions of opposite signs are localized around the $K$ and $K'$ valleys. Although these contributions compensate upon complete occupation of the lower band, their different characteristic excitation energies lead to unequal occupation weights at finite temperature and finite chemical potential. Consequently, the cancellation of the valley contributions becomes incomplete, giving rise to a finite Hall response in the topologically trivial spin sector. The emergence of the two off-center minima therefore reflects the energy-dependent distribution of Berry curvature rather than additional topological phase transitions.

The corresponding anomalous Nernst conductivity is presented in Fig.~\ref{fig:spin1-transport}(b). For the topologically nontrivial $s=-1$ sector, $\alpha_{xy,-}$ exhibits a pronounced antisymmetric dependence on the chemical potential, with a positive extrema in the hole-doped regime and a negative extrema in the electron-doped regime, each attaining a magnitude of approximately $0.6e\kb/h$. A qualitatively different behavior emerges in the $s=+1$ sector, where additional extrema and zero crossings are observed. The origin of these features can be understood from the nonmonotonic energy dependence of the corresponding Hall conductivity shown in Fig.~\ref{fig:spin1-transport}(a). According to the anomalous Mott relation, the low-temperature Nernst response is governed by the energy derivative of the zero-temperature Hall conductivity. Consequently, changes in the slope of the Hall conductivity associated with the competing valley contributions give rise to successive sign reversals in the Nernst response. At the finite temperature considered here, these features are broadened by the entropy weighting of the thermally accessible electronic states. Particularly noteworthy is the emergence of chemical-potential regions in which the two spin sectors exhibit Nernst conductivities of opposite signs, despite having Hall conductivities of the same sign. This indicates that the spin selectivity of the transverse thermoelectric response can differ substantially from that of the electrically induced Hall response.

The chemical-potential dependence of the normalized thermal Hall conductivity, $\kappa_{xy}/T$, for the two spin sectors is presented in Fig.~\ref{fig:spin1-transport}(c). The $s=-1$ sector exhibits a broad negative thermal Hall response in the vicinity of charge neutrality, whereas the $s=+1$ sector develops a comparatively weaker response with a more structured chemical-potential dependence. In particular, the appearance of a central minimum together with additional off-center features in the $s=+1$ sector distinguishes its thermal Hall profile from the corresponding electrical Hall response. This distinction originates from the second energy moment of the energy-resolved Hall conductivity entering the thermal Hall coefficient. As a result, electronic states distributed over a broader thermally accessible energy window can contribute appreciably to transverse heat transport. Although the $s=+1$ sector does not support a topologically protected chiral edge channel, as demonstrated in Fig.~\ref{fig:ribbon}(b), it nevertheless contributes to the intrinsic thermal Hall response at $\kb T/t=0.15$. This observation establishes that a single-spin Chern phase does not necessarily imply completely spin-polarized transverse heat transport at finite temperatures.

Having established the spin-resolved transport characteristics of the $C=+1$ phase, we now investigate the consequences of reversing the helicities of the applied optical field. For the corresponding driving parameters, the system realizes a $C=-1$ phase with spin-resolved Chern indices $(C_-,C_+)=(0,-1)$. As shown in Fig.~\ref{fig:spin1-transport}(d), the anomalous Hall conductivity reverses its sign, while the dominant contribution is transferred from the $s=-1$ to the $s=+1$ sector. The latter exhibits a pronounced positive maximum near charge neutrality, whereas the topologically trivial $s=-1$ sector displays two comparatively weaker off-center maxima. A comparison between Figs.~\ref{fig:spin1-transport}(a) and \ref{fig:spin1-transport}(d) therefore reveals that reversing the optical helicities simultaneously reverses the direction of the anomalous Hall response and interchanges the topologically active spin sector.

A similar interchange of the spin-resolved transport characteristics is observed in the anomalous Nernst conductivity, as shown in Fig.~\ref{fig:spin1-transport}(e). In contrast to Fig.~\ref{fig:spin1-transport}(b), the dominant Nernst response is now associated with the $s=+1$ sector, with a negative extrema in the hole-doped regime and a positive extrema in the electron-doped regime. Meanwhile, the $s=-1$ sector exhibits additional extrema and zero crossings arising from the competing Berry-curvature contributions of the topologically trivial band. The simultaneous reversal of the Nernst response and interchange of its spin character reflect the helicity-dependent reconstruction of the underlying Berry-curvature distribution. Consequently, the polarization configuration of the incident light provides a means of controlling both the direction and spin composition of the transverse thermoelectric current.

The corresponding thermal Hall response in the $C=-1$ phase is presented in Fig.~\ref{fig:spin1-transport}(f). Both spin sectors predominantly exhibit positive thermal Hall conductivities, with the $s=+1$ sector providing the dominant contribution near charge neutrality. In contrast, the $s=-1$ sector exhibits a weaker and more structured response, analogous to that of the topologically trivial $s=+1$ sector in Fig.~\ref{fig:spin1-transport}(c). The reversal of the thermal Hall response is consistent with the reversal of the integrated Berry flux of the topologically active occupied band. Moreover, the interchange of the dominant spin contributions demonstrates that the optical helicities can be employed to control the spin character of transverse heat transport without modifying the underlying antiferromagnetic configuration.

In the $|C|=2$ phases, both spin sectors exhibit nearly identical anomalous Hall, Nernst, and thermal Hall responses, with their signs reversing upon reversal of the optical helicities while maintaining negligible spin imbalance at the selected optical parameters. The corresponding numerical results are not shown here.

\subsection{Valley partition and low-temperature behavior}
\begin{figure*}[ht!]
 \centering\includegraphics[width=.93\textwidth]{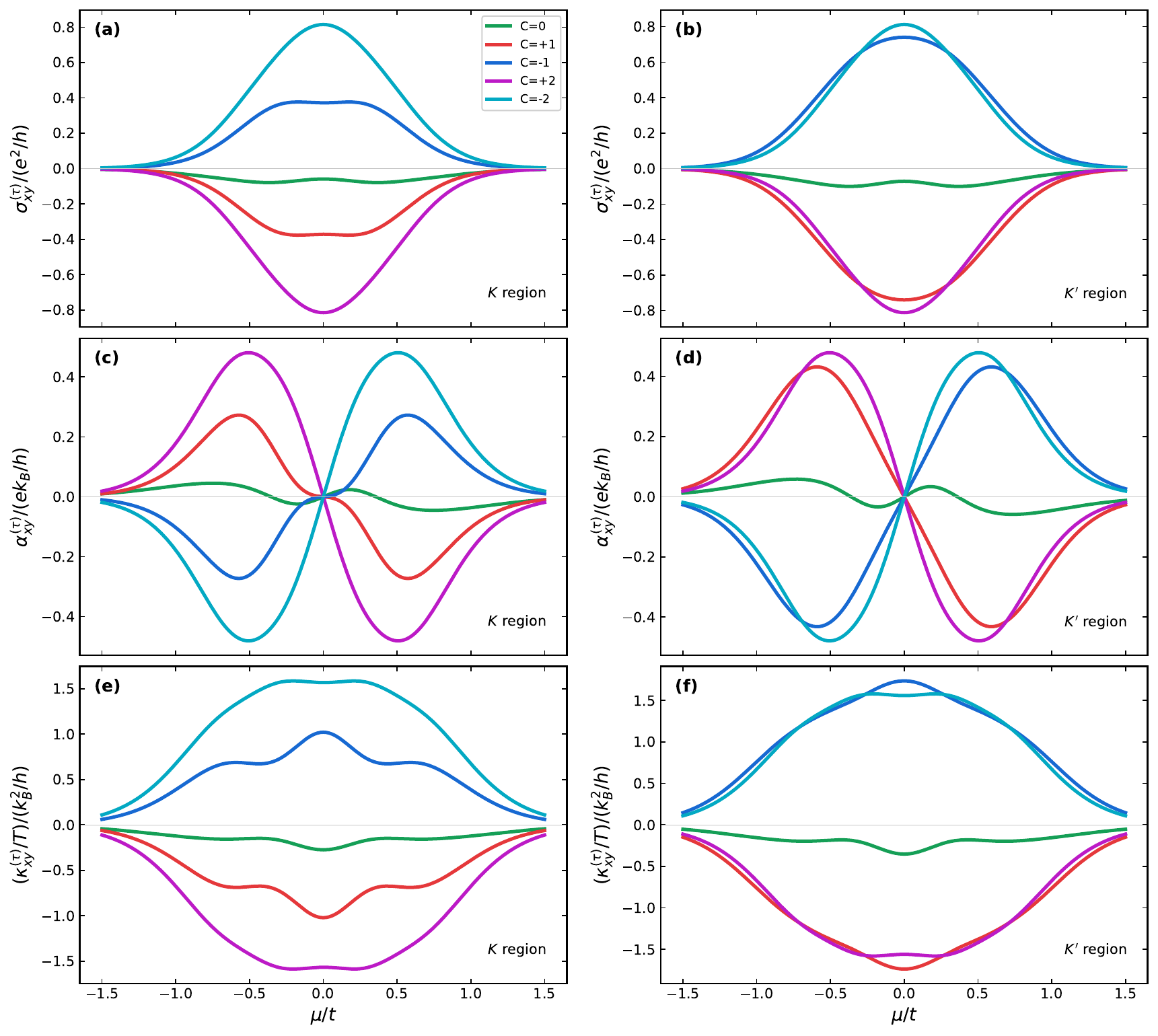}
 \caption{\textbf{Valley-region contributions to the effective-band response in $C=0,\pm1,\pm2$ phases.} Left and right columns refer to complementary regions surrounding $K$ and $K'$. Rows show Hall, Nernst, and thermal Hall kernels at $\kb T/t=0.15$. The valley-resolved integrals are partition-dependent momentum-space diagnostics; their sum reconstructs the full Brillouin-zone response.}
 \label{fig:valley-transport}
\end{figure*}
Figure~\ref{fig:valley-transport} presents the valley-resolved anomalous Hall, Nernst, and thermal Hall responses for representative topological phases characterized by $C=0,\pm1,\pm2$. The left and right columns correspond to the contributions from complementary momentum-space regions surrounding the $K$ and $K'$ valleys, respectively. As shown in Fig.~\ref{fig:valley-transport}(a), the anomalous Hall conductivity associated with the $K$ valley exhibits a pronounced dependence on the underlying Chern topology. In particular, the central Hall magnitude increases from approximately $0.4e^2/h$ in the $|C|=1$ phases to $0.8e^2/h$ in the $|C|=2$ phases, accompanied by a reversal of its sign between positive and negative Chern sectors. In contrast, the Hall conductivities associated with the $K'$ valley exhibit comparatively smaller variations between the two nontrivial Chern sectors of the same sign, as evident from Fig.~\ref{fig:valley-transport}(b). These observations indicate that, for the selected optical configurations, the enhancement of the total Hall conductivity upon transitioning from the $|C|=1$ to the $|C|=2$ phase originates predominantly from the reconstruction of Berry curvature around the $K$ valley. This interpretation is consistent with the Berry-curvature distributions presented in Fig.~\ref{fig:origberry}, where increasing the relative optical phase from $\phi=0$ to $\phi=\pi/2$ induces a reversal of the Berry curvature around $K$ in one of the spin sectors. Interestingly, the topologically trivial phase ($C=0$) also exhibits weak finite Hall responses, reflecting the incomplete cancellation of occupation-weighted Berry-curvature contributions at finite temperature.

The valley-dependent reconstruction of Berry curvature is further manifested in the anomalous Nernst conductivity. As shown in Fig.~\ref{fig:valley-transport}(c), the Nernst response associated with the $K$ valley exhibits extrema of approximately $0.5e\kb/h$ for the $|C|=2$ phases, whereas considerably weaker extrema of approximately $0.3e\kb/h$ are obtained for the $|C|=1$ phases. In comparison, the anomalous Nernst conductivities associated with the $K'$ valley exhibit relatively modest differences between the two nontrivial Chern sectors, as shown in Fig.~\ref{fig:valley-transport}(d). The antisymmetric dependence of the Nernst conductivity on the chemical potential follows from the symmetric energy spectrum and opposite Berry curvatures of the upper and lower bands, as discussed in connection with Fig.~\ref{fig:protocol-transport}(b). The different magnitudes of the valley-resolved Nernst responses reflect the distinct energy dependences of the corresponding Hall conductivities, consistent with the anomalous Mott relation in the low-temperature regime. Furthermore, the weak Nernst response observed in the $C=0$ phase originates from the unequal entropy weighting of compensating Berry-curvature contributions away from charge neutrality.

The corresponding valley-resolved normalized thermal Hall conductivities are presented in Figs.~\ref{fig:valley-transport}(e) and \ref{fig:valley-transport}(f). For the $K$ valley, the $|C|=1$ phases exhibit a comparatively weaker thermal Hall response with a more pronounced structure near charge neutrality, whereas the $|C|=2$ phases are characterized by broader profiles with enhanced magnitudes. In contrast, the thermal Hall responses associated with the $K'$ valley exhibit relatively similar chemical-potential dependences for both nontrivial Chern sectors. The broader features of the thermal Hall conductivity, compared with those of the corresponding electrical Hall conductivity, can be attributed to the second energy moment of the energy-resolved Hall function, which enhances the relative contributions of thermally accessible states away from the chemical potential. Consequently, the distinction between the thermal Hall responses of the $|C|=1$ and $|C|=2$ phases is predominantly manifested in the $K$ valley for the selected optical parameters.

\begin{figure*}[t]
 \centering\includegraphics[width=.94\textwidth]{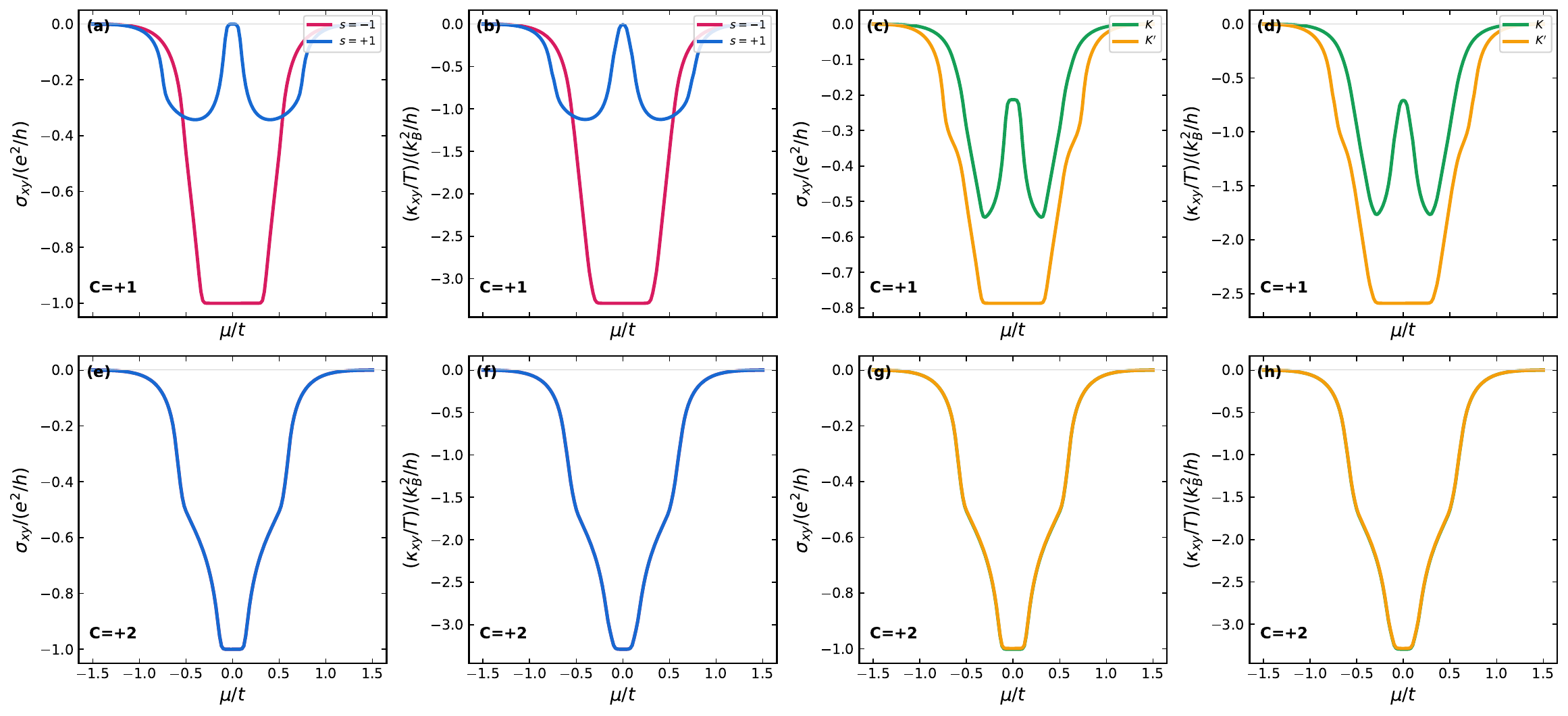}
 \caption{\textbf{Low-temperature spin and valley decomposition.} At $\kb T/t=0.01$, the upper row describes a $C=+1$ representative and the lower row a $C=+2$ representative. Columns resolve spin contributions to $\sigma_{xy}$ and $\kappa_{xy}/T$ and complementary valley-region contributions to the same kernels. The displayed low-$T$ results are equilibrium-occupation band-geometric limits.}
 \label{fig:lowT-transport}
\end{figure*}

Figure~\ref{fig:lowT-transport} illustrates the spin- and valley-resolved anomalous Hall and normalized thermal Hall conductivities at a reduced temperature of $\kb T/t=0.01$ for the representative $C=+1$ and $C=+2$ phases. For the $C=+1$ phase, characterized by $(C_-,C_+)=(1,0)$, the anomalous Hall conductivity of the $s=-1$ sector develops a quantized plateau at $-e^2/h$ within the insulating gap, whereas the contribution from the $s=+1$ sector approaches zero, as shown in Fig.~\ref{fig:lowT-transport}(a). A comparison with the finite-temperature results presented in Fig.~\ref{fig:spin1-transport}(a) reveals that the Hall response of the topologically trivial spin sector near charge neutrality is substantially suppressed upon lowering the temperature. Nevertheless, the two off-center minima persist outside the insulating gap, originating from the unequal occupation weighting of compensating Berry-curvature contributions when the chemical potential intersects the electronic bands. The central quantized plateau, in contrast, directly reflects the nontrivial Chern topology of the $s=-1$ sector.

The corresponding spin-resolved thermal Hall conductivities are shown in Fig.~\ref{fig:lowT-transport}(b). Within the insulating gap, the normalized thermal Hall conductivity of the topologically nontrivial spin sector approaches $-\pi^2\kb^2/(3h)$, whereas that of the topologically trivial sector vanishes. The close correspondence between the Hall and normalized thermal Hall profiles is consistent with the anomalous Wiedemann--Franz relation, according to which their ratio is governed by the universal Lorenz number in the low-temperature limit. Since the energy-resolved Hall conductivity remains constant within the insulating gap, its first energy moment vanishes in the low-temperature limit, while the temperature-normalized second moment retains a finite contribution. Consequently, the anomalous Nernst conductivity vanishes in this regime, despite the finite quantized Hall and normalized thermal Hall responses.

Further insight into the momentum-space origin of these quantized responses can be obtained from the valley-resolved conductivities presented in Figs.~\ref{fig:lowT-transport}(c) and \ref{fig:lowT-transport}(d). In the $C=+1$ phase, the dominant contributions to the insulating Hall and normalized thermal Hall responses originate from the momentum-space region surrounding the $K'$ valley. In contrast, the Berry-curvature contributions associated with the $K$ valley largely compensate near charge neutrality, resulting in substantially weaker transverse responses within the insulating gap. Away from the gap, however, pronounced off-center minima emerge owing to the modification of the occupation-dependent Berry-curvature weighting. This valley asymmetry is consistent with the curvature distributions at $\phi=0$ presented in Fig.~\ref{fig:origberry}, where the spin-resolved Berry-curvature contributions around $K$ possess opposite signs, whereas those around $K'$ reinforce each other. Although their sum recovers the quantized full-zone response, the individual valley-region contributions are not generally quantized.

A qualitatively different transport regime emerges in the $C=+2$ phase, where both spin sectors possess nontrivial Chern topology. As shown in Fig.~\ref{fig:lowT-transport}(e), the anomalous Hall conductivities of both spin sectors approach the same quantized value of $-e^2/h$ within the insulating gap. Similarly, their normalized thermal Hall conductivities approach $-\pi^2\kb^2/(3h)$, as evident from Fig.~\ref{fig:lowT-transport}(f). The constructive addition of the two spin contributions therefore yields $\sigma_{xy}\to-2e^2/h$ and $\kappa_{xy}^{(0)}/T\to-2\pi^2\kb^2/(3h)$, establishing the correspondence between the enhanced quantized transverse response and the emergence of an additional topologically nontrivial spin channel. Furthermore, the valley-resolved Hall and normalized thermal Hall conductivities exhibit nearly coincident profiles, as shown in Figs.~\ref{fig:lowT-transport}(g) and \ref{fig:lowT-transport}(h), respectively. This near equality reflects the comparable energy-dependent Berry-curvature contributions from the two inequivalent valley regions at the selected optical parameters, rather than a universal consequence of the $C=2$ topology.

\section{Conclusions}

In this work, we investigated the spin-selective Floquet topology and anomalous transverse transport properties of a honeycomb antiferromagnet subjected to counter-rotating bichromatic circularly polarized light. We demonstrated that the interplay between the phase-dependent light-induced Floquet mass and the staggered exchange field resulted in a rich topological phase diagram characterized by Chern numbers $C=0,1,2$. In particular, we identified two distinct $C=1$ phases in which the nontrivial band topology and the associated chiral edge states were carried by opposite spin sectors. We also identified a multicritical point near $(\phi/\pi,r)=(1/2,0.984)$, at which simultaneous band-gap closings occurred in opposite spin sectors at inequivalent valleys. The spin-resolved band structures, Berry-curvature distributions, quasienergy-gap winding invariants, and ribbon spectra consistently supported the emergence of these spin-selective topological phases. Furthermore, we examined the manifestations of the light-induced Berry-curvature reconstruction in the anomalous Hall, Nernst, and thermal Hall conductivities. We found that the transverse responses in the $C=\pm1$ phases were predominantly governed by a single topologically nontrivial spin sector, whereas both spin sectors contributed to the corresponding responses in the $C=\pm2$ phases. The spin- and valley-resolved transport coefficients revealed that optical configurations characterized by identical total Chern numbers could nevertheless exhibit distinct transport characteristics owing to differences in the energy-dependent distribution of Berry curvature. We further showed that, in the low-temperature insulating regime, the anomalous Hall and normalized thermal Hall conductivities approached their Chern-number-dependent quantized values, in agreement with the anomalous Wiedemann--Franz relation, while the anomalous Nernst conductivity vanished. Overall, our findings established bichromatic illumination as a versatile means of controlling the band topology, chiral edge states, and spin- and valley-resolved anomalous transverse transport in compensated antiferromagnets. Within the equilibrium occupation approximation, the present study provided a unified description of the interplay between Floquet engineering, spin-selective topology, and anomalous thermoelectric and thermal transport. These findings opened avenues for the optical manipulation of spin-dependent charge and heat transport in antiferromagnetic quantum materials.

\bibliographystyle{apsrev4-2}
\bibliography{references}
\end{document}